# A battery-free gastric-resident robot with on-demand submucosal interfacing

Baijia Liang[1†], Sishen Yuan[1†*], Godwin Ponraj[2†], Zhen Li[3†], Yang Yang[1], Ruiyang Zhang[4], Tinghua Zhang[4], Shijian Su[5], Jialu Fu[3], Botao Lin[1], Jiaxun Xiang[3], Xiao Liang[3], Wu Yuan[4], Hongliang Ren[1,2*]

[1] Department of Electronic Engineering, The Chinese University of Hong Kong, Hong Kong SAR
[2] Department of Biomedical Engineering, National University of Singapore, Singapore
[3] Department of Gastroenterology, Qilu Hospital of Shandong University, China
[4] Department of Biomedical Engineering, The Chinese University of Hong Kong, Hong Kong SAR
[5] College of Engineering, Huaqiao University, Quanzhou, China
†Contributed equally; *Corresponding authors. Email: sishenyuan@cuhk.edu.hk; hren@cuhk.edu.hk.

## ABSTRACT

Gastric-resident robots could enable repeated assessment and local treatment of gastric-wall lesions after a single placement. Yet in the dynamic gastric environment, prolonged residence alone does not ensure repeatable access beneath the mucus–epithelial barrier: an interface must reach tissue targets on demand, withdraw between interventions, and remain available for reuse. Here, we present a battery-free tandem capsule robot that uses staged magnetic inputs to deploy, load, and retract a kirigami tissue interface while an origami scaffold remains expanded and latched, and to unlock the scaffold for linearization in a separate step. We demonstrated the interface sequence in an enclosed ex vivo porcine stomach and verified scaffold release separately. In ex vivo pyloric tests, mean peak extraction force was 19.65 N for the tethered deployed configuration and 1.21 N for the linearized configuration, a 16.2-fold difference across three trials per configuration. Calibration measured a magnetic loading force of approximately 0.34 N. Optical coherence tomography visualized needle entry, and histology from a separate ex vivo experiment identified iron-tracer deposits in the gastric mucosa and submucosa. Following endoscopic placement in a 44-kg pig, the robot remained in the stomach through day 7, when follow-up endoscopy confirmed that the scaffold was still expanded. Proof-of-concept experiments demonstrated radio-frequency temperature readout, wirelessly powered electrode output, needle heating, and triggered fluid release. This robotic architecture combines prolonged gastric residence with on-demand, reversible submucosal interfacing and independently controlled retention release.

***One Sentence Summary***: A battery-free gastric robot combines reversible submucosal access with sustained residence and controlled retention release.

# INTRODUCTION

Gastric wall lesions may require more than one endoscopic procedure for diagnosis or local treatment (*1-4*). After a single placement, a gastric-resident device could remain available between procedures (*5, 6*). Intragastric balloons provide a clinical precedent for gastric residence (*7*), and gastroretentive delivery systems illustrate several ways to prolong residence (*8-10*). For procedures that target tissue within the wall, mucus and the gastric epithelium limit access from the lumen (*11, 12*).

Direct access to the gastric submucosa enables biochemical sampling, electrical recording, and local intervention within the gastric wall. Submucosal microdialysis detected increases in the lactate-to-pyruvate and lactate-to-glucose ratios during experimental gastric ischemia in rats (*13*), and electrodes anchored in the submucosa recorded gastric slow waves in pigs and in three patients (*14*). Electrical stimulation through needle electrodes reaching the submucosa evoked local gastric muscle contractions in pigs (*15*). In a porcine gastric endoscopic resection model, a drug-loaded hydrogel injected into the submucosa improved intraoperative hemostasis and subsequent wound healing (*16*). For drugs released into gastric fluid, transport into the wall still depends on passage across mucus and the epithelium (*11, 12*). Gastric fluid can also shunt current during stimulation from the lumen (*17*). Gastric-resident platforms have sustained wireless communication or enabled on-demand drug release into the lumen (*5, 6*). Gastric auto-injectors have delivered macromolecules into the wall for systemic uptake (*18, 19*), and a retractable version of L-SOMA demonstrated automatic needle withdrawal after injection (*18*). For intermittent intervention, a resident robot needs to maintain gastric retention when the tissue interface is withdrawn and keep that interface available for redeployment.

A capsule-scale device needs to remain compact during placement and expand in the stomach to resist pyloric passage (*8-10*). Its tissue interface needs to switch between a protected state and a deployed configuration that can apply a directed load to the gastric wall. Wireless power transfer provides a route to operating gastrointestinal devices without an onboard battery (*20, 21*). For mechanical operation, external magnetic fields and their gradients can exert forces and torques directly on embedded magnets, enabling positioning, structural reconfiguration, and tissue loading without onboard motors (*22-24*). The external field acts on both the tissue interface and the retention mechanism, so an input intended to steer the device or deploy the interface can also act on the retention latch. Once the scaffold has expanded, the magnetic actuation sequence needs to keep it latched during positioning, interface deployment, tissue loading, and withdrawal. A separate magnetic input can then unlock the scaffold when gastric retention is no longer needed.

Here we present a battery-free gastric-resident robot that uses staged external magnetic inputs to deploy and retract a tissue interface while an expanded scaffold maintains gastric retention. A separate magnetic input unlocks the scaffold and allows it to linearize when retention is no longer needed. The tandem design pairs a resettable kirigami tissue interface (Cap-A) with a magnetically latched origami retention scaffold (Cap-B). Drawing on MagCeptor (*25*), the two mechanisms use direction-dependent magnetic responses to switch at different stages of the shared external-field sequence. In an enclosed ex vivo porcine stomach, we deployed the interface, loaded it against the gastric wall, and returned it to its protected state while the scaffold remained expanded. A separate ex vivo test demonstrated magnetic latch release and subsequent scaffold linearization. In ex vivo pyloric extraction tests, the mean peak extraction force was 19.65 N for the tethered deployed configuration and 1.21 N for the linearized configuration, a 16.2-fold difference across three trials per configuration. Optical coherence tomography visualized needle entry during stage-driven loading, and histology from an ex vivo experiment identified iron-tracer deposits in the gastric mucosa and submucosa. After endoscopic placement in a 44-kg pig, follow-up endoscopy on day 7 showed that the robot was still in the stomach with its scaffold expanded. Separate proof-of-concept experiments demonstrated radio-frequency temperature readout, wirelessly powered electrode output, needle heating, and triggered fluid release. By keeping the scaffold expanded during interface withdrawal, this robotic architecture could support intermittent submucosal intervention after a single gastric placement.

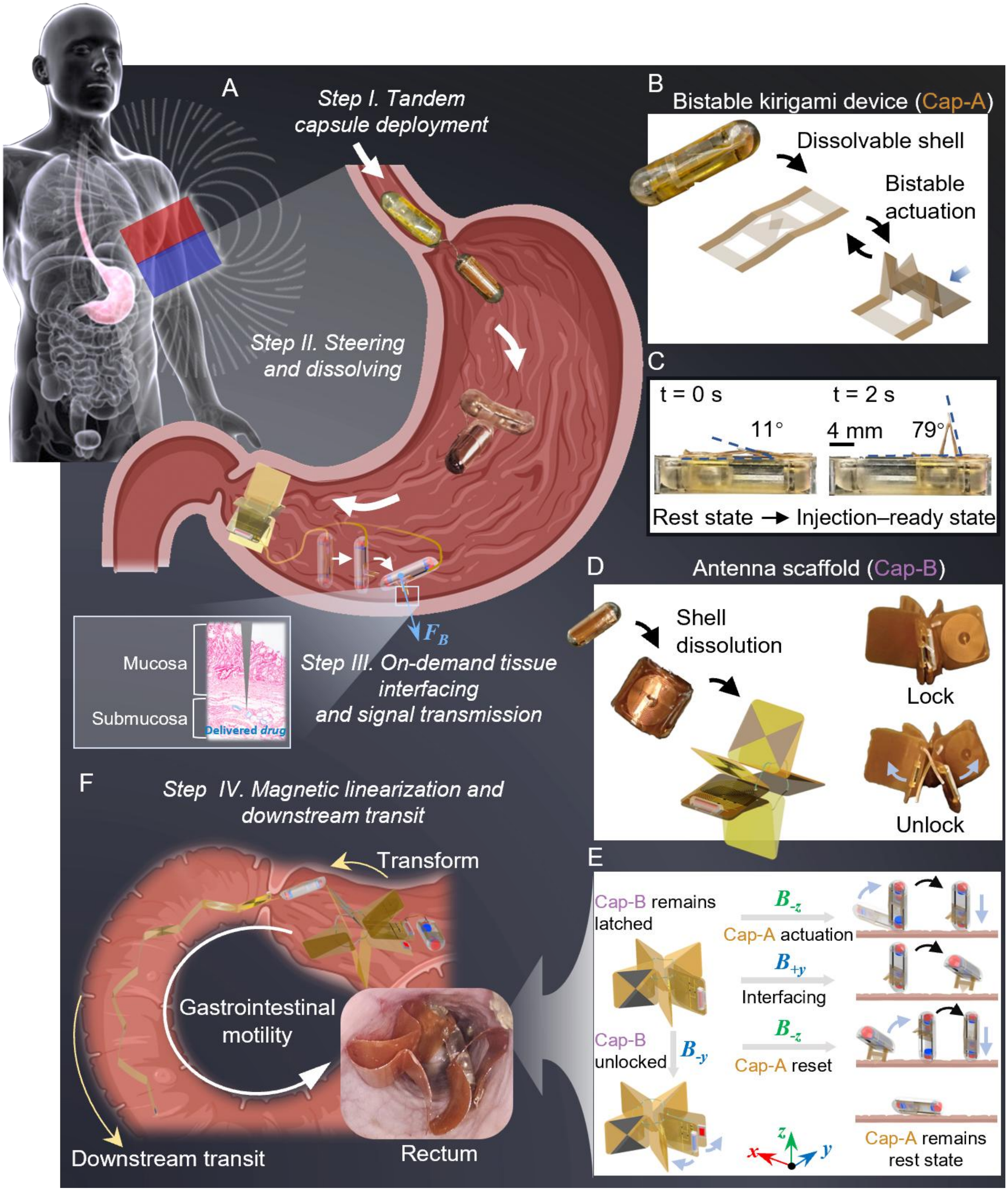

**Fig. 1. Concept, modular architecture, and coordinated magnetic operation of a battery-free tandem capsule robot for gastric residence and on-demand submucosal interfacing.**

(**A**) Intended system-level workflow. The tissue-interfacing module, Cap-A, and the gastric-retention module, Cap-B, are connected in tandem and introduced into the stomach in capsule-format packages (step I). External magnetic steering and protective-shell dissolution (step II) precede scaffold deployment, on-demand tissue interfacing, and wireless signal transmission (step III). The inset illustrates tracer-based staining used to verify the deposition site relative to the mucosal and submucosal layers. $\boldsymbol{F}_\mathrm{B}$ denotes the magnetic force.

(**B**) Cap-A architecture and reversible kirigami actuation. A dissolvable shell encloses a bistable kirigami mechanism coupled to an internal magnetic actuator. Actuator translation transforms the structure between a nearly planar, low-profile configuration and an elevated, protruding tissue-interface configuration, enabling protected stowage and on-demand interface exposure.

(**C**) Representative capsule-integrated configurations of Cap-A. Frames at t = 0 and 2 s show the rest and injection-ready states, respectively, with the kirigami angle increasing from approximately 11° to 79°. Time labels identify the displayed frames rather than the switching duration. Scale bar, 4 mm.

(**D**) Deployment and magnetic locking of the Cap-B antenna scaffold. Shell dissolution releases an origami-inspired flexible printed circuit board (F-PCB), allowing expansion into a gastric-retention scaffold stabilized by a magnetic latch. Photographs on the right show the locked and unlocked latch configurations.

(**E**) Direction- and configuration-dependent magnetic coordination of the two modules. Under the illustrated capsule poses, $\boldsymbol{B}_{\text{-z}}$ drives Cap-A deployment and, after capsule reorientation, interface reset; $\boldsymbol{B}_{\text{+y}}$ enables tissue interfacing. Cap-B remains latched throughout these Cap-A operations. A subsequent $\boldsymbol{B}_{\text{-y}}$ input releases the Cap-B latch while Cap-A remains in its low-profile rest state. Field directions are referenced to the illustrated coordinate system; arrows indicate the associated rotations and translations.

(**F**) Intended post-intervention reconfiguration and downstream transit (step IV). Magnetic latch release permits Cap-B to reconfigure from the expanded retention scaffold into a low-profile linearized configuration intended to facilitate pyloric passage and gastrointestinal-motility-assisted downstream transit. The endoscopic inset shows the rectum for anatomical context.

# RESULTS

## A tandem architecture separates gastric retention from temporary tissue engagement

Combining gastric residence with temporary tissue access required an expanded retention geometry to persist while a penetrating interface was deployed, loaded and subsequently returned to a protected state. We addressed these requirements with a battery-free tandem assembly comprising two serially connected modules: Cap-A provided a resettable tissue interface, and Cap-B formed an expandable gastric-retention scaffold (Fig. 1A). Each module was individually packaged within a size-000 capsule envelope, maintaining a capsule-scale cross-section during delivery. A compliant, electrically insulated tether mechanically coupled the modules while accommodating relative bending and rotation. Its conductors also provided an electrical routing path in the electrode-output configuration.

The modules implemented complementary structural transitions. In Cap-A, guided magnetic mover translation drove a bistable kirigami structure between a nearly planar, protected rest state and an elevated, protruding tissue-interface state (Fig. 1B,C). This transformation exposed the interface for a separate tissue-loading maneuver and permitted its subsequent retraction. In Cap-B, shell dissolution released an origami-inspired flexible printed circuit board (F-PCB) scaffold for expansion, while a magnetic latch maintained the deployed geometry (Fig. 1D). Magnetic endpoint capture in Cap-A and latch attraction in Cap-B maintained the interface configurations and expanded scaffold without continuous external holding fields (Fig. S2).

Coordination depended on the joint configuration of the local magnetic arrangements, external-magnet position and orientation, capsule pose and initial mechanism state (Fig. 1E). Under the illustrated configurations, a ($\boldsymbol{B}_{\text{-z}}$) input drove Cap-A deployment and, following capsule reorientation, interface reset; a ($\boldsymbol{B}_{\text{+y}}$) configuration enabled tissue-directed loading. Cap-B remained latched throughout these operations. A subsequent ($\boldsymbol{B}_{\text{-y}}$) input released the Cap-B latch while Cap-A remained in its rest state, permitting scaffold linearization (Fig. 1E,F). The architecture therefore allowed tissue engagement to end while preserving the expanded retention geometry, with release of the retention constraint reserved for a later operation.

## Kirigami contact mechanics enable reversible interface deployment

Cap-A required substantial out-of-plane interface projection from a compact housing, followed by recovery of a protected, low-profile configuration. We coupled a guided magnetic mover to a kirigami structure comprising two base panels, a needle-bearing panel and a support panel, fabricated from 0.2-mm polystyrene with polyimide-tape hinges (Fig. 1B and Fig. S1A,B). The relative lengths of the needle-bearing panel, (e), and support panel, (f), determined their engagement during folding. Panel contact consequently acted as a geometric constraint that shaped elastic deformation during deployment and reset. Finite-element analysis linked changes in reaction force to evolving deformation and panel-contact configurations during both transitions (Fig. 2A).

Mechanical tests established the dependence of this response on panel geometry. The tested ratios (f/e = 0.80) and 0.88 produced monostable-contact responses, whereas ratios of 0.64 and 0.72 produced contact-mediated bistable responses with distinct activation and reset transitions. At ratios of 0.48 and 0.56, effective panel contact was absent and the corresponding bistable transition was not observed (Fig. S1C–E). Thus, the bistable response depended on how the two panels engaged during folding. Prototypes with nominal scale factors of 1, 3 and 6 preserved the qualitative bistable-contact response across the three tested sizes (Fig. S1F).

Magnetic switching supplied the reversible translation required to traverse these structural configurations. Building on the MagCeptor design principle established in our previous work (*25*), we used local magnetic interactions to program a capsule-scale actuator comprising two oppositely magnetized fixed stators and a freely rotatable spherical mover constrained to translate along a guide rail (Fig. 2B and Fig. S2). An appropriately directed external field physically reoriented the mover, switching its interaction with the adjacent stator from attraction to repulsion and initiating translation toward the opposite stator (Fig. 2B,C). Reversing the switching-field direction relative to the stators initiated mover return and interface reset. Magnetic capture near either endpoint maintained the corresponding configuration after field removal, combining reversible structural transformation with passive state retention.

An analytical magnetic dipole model predicted forward and reverse mover translation under the prescribed field sequence (Fig. 2D, Supplementary Note 1 and Fig. S3). The model assumed quasistatic alignment of the mover with the local total magnetic field and calculated its translational trajectory from the resulting forces. The illustrated sequence included annotated applied-field conditions of −82 and +82 mT and produced a calculated peak internal axial magnetic-force magnitude of approximately 1.35 N. Capsule-integrated images showed the kirigami angle increasing from approximately 11° to 79°, demonstrating the conversion of a nearly planar stored interface into an elevated, near-upright configuration (Fig. 1C). Representative high-speed measurements resolved activation and reset over tens of milliseconds (Fig. 2E and Movie S1). The coupled mechanism therefore enabled interface exposure and endpoint holding before a separate tissue-loading maneuver, with reverse actuation restoring the protected configuration.

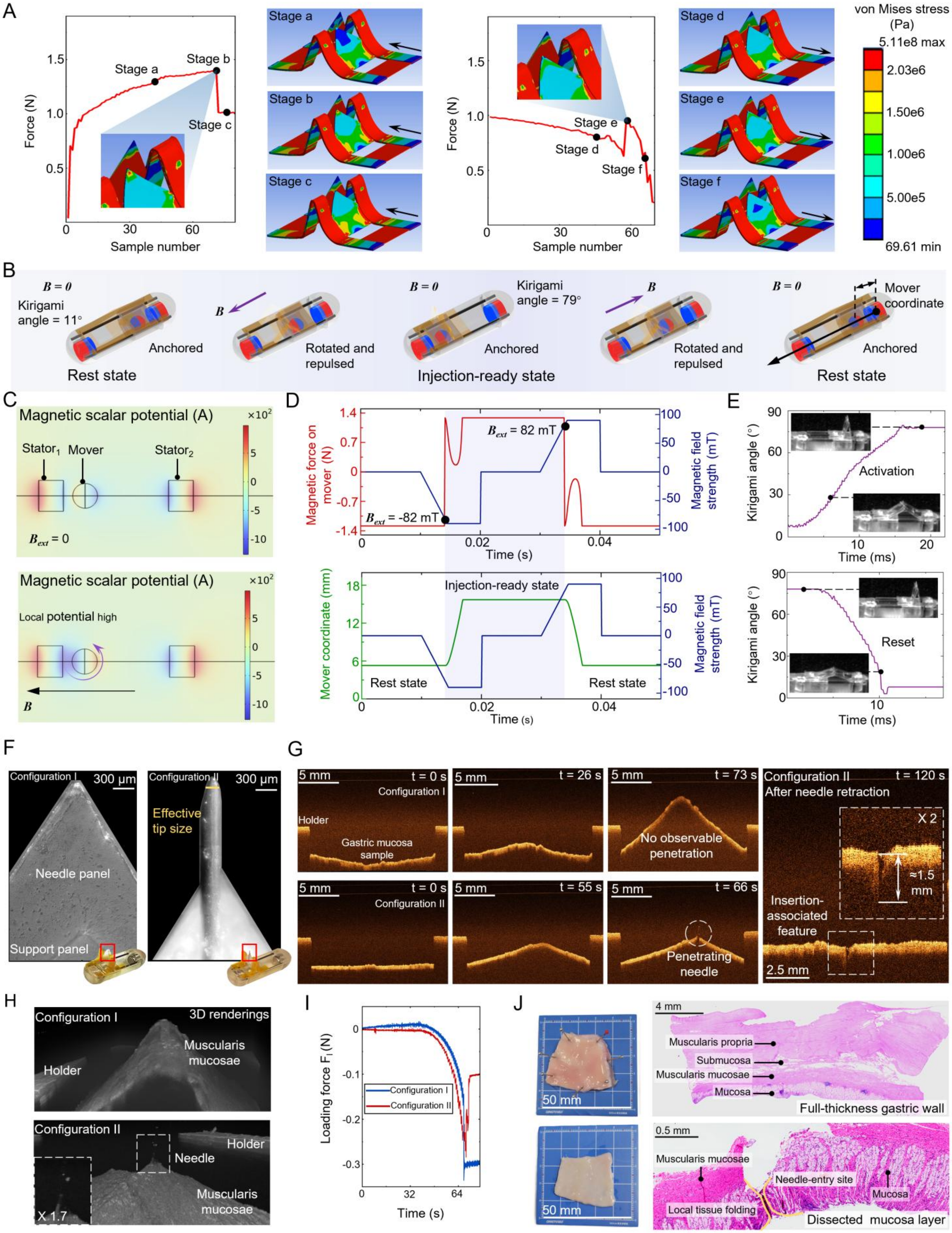

A
Force (N)
1.5
1.0
0.5
0
30
60
Sample number
Stage a
Stage b
Stage c
Stage a
Stage b
Stage c
Force (N)
1.5
1.0
0.5
0
30
60
Sample number
Stage e
Stage d
Stage f
Stage d
Stage e
Stage f
von Mises stress (Pa)
5.11e8 max
2.03e6
1.50e6
1.00e6
5.00e5
69.61 min
B
$B = 0$
Kirigami angle = 11°
Anchored
Rest state
$B$
Rotated and repulsed
$B = 0$
Kirigami angle = 79°
Anchored
Injection-ready state
$B$
Rotated and repulsed
$B = 0$
Mover coordinate
Anchored
Rest state
C
Magnetic scalar potential (A)
$\times 10^2$
$Stator_1$
Mover
$Stator_2$
5
0
-5
-10
$B_{ext} = 0$
Magnetic scalar potential (A)
$\times 10^2$
Local potential high
5
0
-5
-10
$B$
D
Magnetic force on mover (N)
1.4
0.7
0
-0.7
-1.4
$B_{ext}$ = 82 mT
$B_{ext}$ = -82 mT
Magnetic field strength (mT)
100
50
0
-50
-100
0
0.02
0.04
Time (s)
Mover coordinate (mm)
18
12
6
0
Injection-ready state
Rest state
Rest state
Magnetic field strength (mT)
100
50
0
-50
-100
0
0.02
0.04
Time (s)
E
Kirigami angle (°)
90
60
30
0
Activation
10
20
Time (ms)
Kirigami angle (°)
90
60
30
0
Reset
10
Time (ms)
F
Configuration I
300 μm
Needle panel
Support panel
Configuration II
300 μm
Effective tip size
G
5 mm
t = 0 s
Configuration I
Holder
Gastric mucosa sample
5 mm
t = 26 s
5 mm
t = 73 s
No observable penetration
5 mm
t = 0 s
Configuration II
5 mm
t = 55 s
5 mm
t = 66 s
Penetrating needle
Configuration II
t = 120 s
After needle retraction
X 2
≈1.5 mm
Insertion-associated feature
2.5 mm
H
Configuration I
3D renderings
Muscularis mucosae
Holder
Configuration II
Holder
Needle
Muscularis mucosae
X 1.7
I
Loading force $F_l$ (N)
0
-0.1
-0.2
-0.3
Configuration I
Configuration II
0
32
64
Time (s)
J
50 mm
50 mm
4 mm
Muscularis propria
Submucosa
Muscularis mucosae
Mucosa
Full-thickness gastric wall
0.5 mm
Muscularis mucosae
Needle-entry site
Mucosa
Local tissue folding
Dissected mucosa layer

**Fig. 2. Mechanical response, reversible magnetic actuation, and OCT-resolved tissue interactions of the Cap-A kirigami interface.**

(**A**) Finite-element analysis of forward activation (left) and reverse resetting (right). Reaction force is plotted against simulation sample number. Black markers identify stages a to f, with corresponding von Mises stress maps illustrating structural deformation. Insets show enlarged views of the panel-contact region.

(**B**) Schematic of reversible magnetic switching. An external field physically reorients the rotatable mover, changes its interaction with the adjacent stator from attraction to repulsion, and initiates translation toward the opposite stator. The coupled kirigami mechanism switches from the low-profile rest configuration (~11°) to the protruded injection-ready configuration (~79°). Reversing the switching-field direction relative to the actuator drives mover return and interface retraction. Magnetic capture near the stators maintains the respective endpoint configurations after removal of the applied field. ($\boldsymbol{B} = 0$) denotes the absence of an externally applied actuation field. The mover-coordinate axis is indicated at right.

(**C**) Simulated magnetic scalar-potential maps for the resting (top) and field-induced reoriented (bottom) mover configurations. Physical rotation of the mover alters the local magnetic interaction and initiates translation away from the adjacent stator. The actuator comprises two fixed stators and a rotatable, translating mover (Fig. S2).

(**D**) Analytical modeling of mover activation and reset using a magnetic dipole model. The upper plot shows the prescribed external-field component (blue) and calculated axial magnetic force on the mover (red); the lower plot shows mover position (green) under the same field sequence (blue). Black markers identify the annotated field values of −82 and +82 mT during activation and reset, respectively. The magnetic dipole model assumes quasistatic alignment of the mover with the local magnetic field (Supplementary Note 1 and Fig. S3).

(**E**) Representative high-speed measurements of the kirigami angle during activation (top) and reset (bottom). Insets show structural configurations corresponding to the marked trajectory points. The trajectories resolve transitions between the low-profile and injection-ready configurations on a timescale of tens of milliseconds. Magnetic actuation is further illustrated in Movie S1.

(**F**) Microscopy images comparing the tissue-interfacing structures of Configuration I and Configuration II. Configuration I incorporates a triangular needle-bearing panel and a support panel, whereas Configuration II incorporates a 30-gauge needle. The yellow annotation indicates the effective tip size of Configuration II. Capsule insets and red boxes locate the illustrated interface regions. Scale bars, 300 μm.

(**G**) Representative time-lapse OCT B-scans during stage-driven loading of ex vivo porcine gastric mucosal specimens. Configuration I produced tissue deformation without observable entry at the displayed time points (0, 26, and 73 s), whereas Configuration II showed progressive deformation and visible needle entry (0, 55, and 66 s). The post-withdrawal image for Configuration II at 120 s highlights an insertion-associated feature with an annotated apparent OCT-axis extent of ~1.5 mm. Dashed boxes identify the region shown at 2× magnification. Time labels refer to the respective recorded sequences. Scale bars, 5 mm in the loading sequences and 2.5 mm in the post-withdrawal image.

(**H**) Three-dimensional OCT renderings showing tissue deformation under Configuration I and needle-associated tissue entry under Configuration II. The holder, needle, and specimen surface viewed from the muscularis mucosae side are indicated. Dashed boxes in the Configuration II rendering identify the region shown at 1.7× magnification.

(**I**) Representative signed force–time traces during stage-driven tissue loading for Configuration I (blue) and Configuration II (red). Configuration I reached a loading magnitude of approximately 0.30 N without observable entry in the corresponding OCT observations. Configuration II exhibited entry associated with a loading magnitude of approximately 0.25 N, followed by a reduction in force magnitude. Numerical loading values refer to magnitudes of the plotted signed forces. OCT visualization and force recording are further illustrated in Movie S2.

(**J**) Gross specimens and representative hematoxylin and eosin–stained sections of full-thickness gastric wall (top) and dissected mucosal tissue after insertion (bottom). Anatomical layers are indicated in the full-wall section. The needle-entry site and adjacent local tissue folding are indicated in the dissected mucosal section. Folding and incomplete delineation of the residual tract preclude histological determination of insertion depth.

Specimen preparation is illustrated in Fig. S7. Scale bars, 50 mm in the gross specimen photographs, 4 mm in the full-thickness section, and 0.5 mm in the dissected mucosal section.

## Interface geometry governs the transition from tissue deformation to entry

Tissue access required the deployed interface to initiate localized entry within the available magnetic loading range. We calibrated magnetic loading of Cap-A independently of the stage-driven tissue-entry experiments. Correcting the sensor response for the direct magnetic influence of $EPM_1$ and for the measurement geometry yielded a loading-force magnitude of approximately 0.34 N at a separation of 47 mm (Fig. S4A,B,E,F). This measurement characterized the load applied to Cap-A, separately from the internal mover force predicted by the actuator model.

We then compared two interface geometries using synchronized OCT imaging and force recording on ex vivo porcine gastric mucosal specimens (Fig. S4C,D). Configuration I incorporated a triangular kirigami needle-bearing panel with a tip width of approximately 0.2 mm and an included angle of 64°. Configuration II incorporated a 30-gauge needle with a shaft outer diameter of approximately 0.3 mm; its localized tip geometry was resolved by microscopy (Fig. 2F). Configuration I produced substantial tissue deformation without observable entry in the displayed sequence, despite reaching a loading magnitude of approximately 0.30 N. Configuration II showed progressive deformation followed by visible needle entry at a loading magnitude of approximately 0.25 N and a subsequent reduction in force magnitude (Fig. 2G,I and Movie S2). Three-dimensional OCT renderings provided complementary spatial views of deformation and needle-associated entry (Fig. 2H). The comparison showed that increasing applied force alone did not ensure entry and identified interface geometry as a key variable governing the observed transition.

Configuration I remained capable of tissue entry under other loading and specimen conditions. A separate ex vivo full-thickness gastric-wall test recorded a peak load of approximately 0.52 N during entry, and an acute, manually applied mouse experiment provided complementary evidence of mucosal penetration (Fig. S5). For Configuration II, the entry-associated load observed in the mucosal tests was compatible in magnitude with the separately calibrated magnetic loading. These findings supported selection of the 30-gauge interface for subsequent magnetic tissue-interfacing experiments.

Following needle withdrawal, OCT revealed an insertion-associated feature with an apparent axial extent of approximately 1.5 mm (Fig. 2G). This value characterizes the visible post-insertion feature. Histological sections supplied anatomical context, but local tissue folding and incomplete delineation of the residual tract limited independent determination of insertion depth (Fig. 2J and Fig. S7). The kirigami folding angle, needle-panel tip angle and needle protrusion length provided additional geometric variables for adjusting exposed interface reach (Fig. S6), linking the choice of tissue-contacting tip to the reversible deployment architecture.

## An origami scaffold combines an expanded retention geometry with magnetic release

Cap-B had to maintain an expanded geometry for gastric retention while remaining convertible to a lower-profile configuration through a subsequent magnetic input. We constructed an origami-inspired F-PCB scaffold incorporating a flexible tether and a latch formed by fixed and rotatable magnets (Fig. 3A) (*26*). Ten serially connected units formed a strip with an unfolded contour length of approximately 200 mm (Fig. 3B). Folding enabled capsule-format packaging with a diameter of approximately 10 mm, whereas deployment produced a maximum transverse span of approximately 42 mm. Latch release permitted a linearized configuration approximately 20 mm wide, with an end-to-end length of approximately 140 mm owing to residual folding and bending (Fig. 3C and Fig. S8A).

Deployment and release used different triggers. A representative 187-s recording in simulated gastric fluid captured progressive shell opening and scaffold release (Fig. 3D). Once deployed, magnetic attraction at the latch maintained the expanded geometry without an applied external actuation field. Under the illustrated configuration, a 90-mT field physically reoriented the rotatable magnet, switched the local interaction from attraction to repulsion and disengaged the latch constraint (Fig. S2B). The scaffold could then adopt a low-profile linearized configuration that persisted after field removal (Movie S3). Magnetic input thus controlled the structural constraint maintaining the retention geometry.

We quantified the mechanical consequences of these configurations using stage-driven pyloric extraction in an excised, distended porcine stomach, with simultaneous force recording and endoscopic observation (Fig. 3E,F). Mean peak extraction forces were 1.21 ± 0.18 N for the linearized state, 3.96 ± 0.46 N for the untethered deployed scaffold and 19.65 ± 0.62 N for the tethered deployed scaffold (mean ± SD; three extraction trials per configuration). The mean resistance of the tethered deployed state was therefore 16.2 times that of the linearized state and 5.0 times that of the untethered deployed state.

Endoscopy showed local folding and reorientation during extraction of the untethered scaffold, whereas extraction of the tethered configuration involved traction-induced pyloric dilation (Movie S4). These observations support a mechanical contribution of the tether to preserving the deployed geometry under load. They are consistent with the interpretation that coupling through the tether–F-PCB assembly redistributes external loads and helps maintain latch engagement (Fig. S8B). Under the tested ex vivo conditions, the coupled expanded structure provided greater resistance to imposed pyloric passage, while magnetic unlocking enabled reconfiguration into a state with substantially lower extraction resistance (*27*).

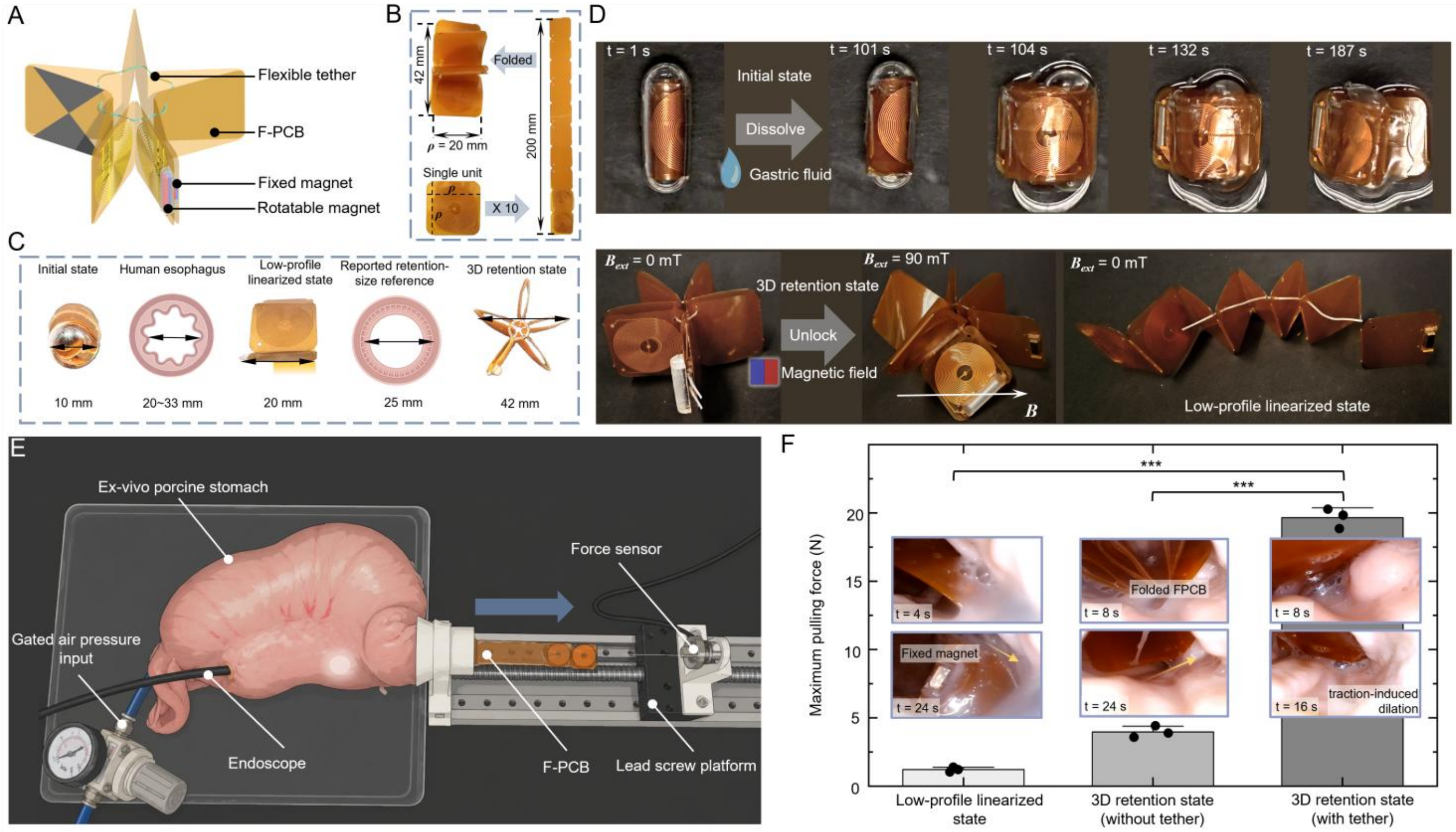

**Fig. 3. Deployment, magnetic reconfiguration, and ex vivo pyloric extraction resistance of the Cap-B retention scaffold.**

(**A**) Structural architecture of Cap-B. The origami-inspired F-PCB scaffold incorporates a flexible tether and a magnetic latch comprising fixed and rotatable magnets. The latch maintains the scaffold in its expanded three-dimensional retention configuration.

(**B**) Unit geometry and folding layout. Ten serially connected units, each with a characteristic dimension ($\rho = 20$) mm, form an F-PCB strip with a contour length of approximately 200 mm. The individual unit, extended strip, and folded assembly are shown. The folded assembly has an annotated height of approximately 42 mm and width of 20 mm.

(**C**) Configuration-dependent dimensions and geometric references. The capsule-packaged state has a diameter of approximately 10 mm, the low-profile linearized state has a transverse width of approximately 20 mm, and the deployed retention scaffold has a maximum transverse span of approximately 42 mm. The illustrated human esophageal diameter range of 20–33 mm and reported retention-size reference of 25 mm provide anatomical and literature-based geometric context. Additional dimensional definitions are provided in Fig. S8.

(**D**) Shell dissolution, scaffold deployment, and magnetic reconfiguration. The upper sequence shows progressive capsule-shell opening and scaffold release in simulated gastric fluid at ($t = 1$), 101, 104, 132, and 187 s. The lower sequence shows the deployed scaffold at ($\boldsymbol{B}_{\text{ext}} = 0$) mT, magnetic latch release at ($\boldsymbol{B}_{\text{ext}} = 90$) mT, and the low-profile linearized configuration after field removal. The applied field reorients the rotatable magnet, disengaging the latch constraint and allowing scaffold reconfiguration. $\boldsymbol{B}_{\text{ext}}$ denotes the magnitude of the externally applied magnetic flux density; zero indicates the absence of an applied actuation field. Deployment and reconfiguration are further illustrated in Movie S3.

(**E**) Ex vivo pyloric extraction setup. An excised porcine stomach was distended through a gated air-pressure inlet. A lead-screw translation stage coupled to a force sensor pulled the scaffold through the pyloric outlet, while endoscopy recorded scaffold deformation and interaction with the pyloric tissue. The arrow indicates the extraction direction.

(**F**) Peak extraction forces for the low-profile linearized state and the three-dimensional retention states without and with the tether. Mean peak forces were $1.21 \pm 0.18$, $3.96 \pm 0.46$, and $19.65 \pm 0.62$ N, respectively ($n = 3$ extraction trials per configuration). Bars indicate means, upper error bars indicate one SD, and dots represent individual trials. The ratios of mean peak forces were 16.2 for the tethered retention state relative to the linearized state and 5.0 relative to the untethered retention state. Endoscopic insets show fixed-magnet passage in the linearized state, folded-scaffold interaction in the untethered retention state, and traction-induced pyloric dilation in the tethered retention state. Time labels identify representative frames within the respective extraction sequences. Brackets indicate comparisons of the tethered retention state with the linearized state and with the untethered retention state. ***($P < 0.001$), determined using two-sided Welch’s t-tests with Holm correction across the two comparisons. The extraction procedure is further illustrated in Movie S4.

## Staged magnetic inputs coordinate interface operation while preserving retention

Because the external magnetic field acts on both modules, each maneuver had to produce the required motion or structural transition while preserving the states needed for subsequent operations. We evaluated this coordination through configuration-specific magnetic calculations and observed operation in an opened ex vivo porcine stomach (Fig. 4). The calculations distinguished the axial force on the Cap-A mover, $\boldsymbol{F}_a$; the Cap-B latch holding-force component, $\boldsymbol{F}_l$; the magnetic loading-force component acting on Cap-A, $\boldsymbol{F}_p$; and capsule torque components $\boldsymbol{T}_x$, $\boldsymbol{T}_y$ and $\boldsymbol{T}_z$. Force and torque signs followed the coordinate conventions shown for each configuration.

$EPM_1$ guided the connected modules from the esophageal side toward the pyloric region (Fig. 4A,B). For the modeled translation geometry, varying the horizontal offset $d$ at a vertical separation ($h = 80$) mm changed both the magnitude and sign of the calculated driving-force component, $\boldsymbol{F}_d$, with positive peaks on the order of 0.2 N (Fig. S4H). B-mode ultrasound provided complementary visualization of Cap-A translation and reorientation adjacent to the gastric wall (Fig. 4C).

After Cap-B deployment near the pylorus, $EPM_2$ first reoriented Cap-A toward an upright configuration (Fig. 4D). The calculated $\boldsymbol{T}_y$ became negative near the closest sampled separation, consistent with the observed rotation. $\boldsymbol{F}_a$ also reversed sign, whereas $\boldsymbol{F}_l$ varied comparatively little and retained its sign. Reorientation therefore coupled changes in capsule torque and internal mover bias; in the tested operation order, this coupling was compatible with the subsequent deployment stage. In the following $EPM_2$ configuration, reversal of $\boldsymbol{F}_a$ supplied the axial drive for kirigami deployment while $\boldsymbol{F}_l$ remained approximately constant (Fig. 4E). The accompanying $\boldsymbol{T}_x$ excursion was small relative to the torque used for tissue loading.

Tissue-directed loading used a different $EPM_1$ configuration after interface exposure (Fig. 4F). As the source approached, the calculated $\boldsymbol{F}_p$ shifted into the tissue-directed attractive direction and $\boldsymbol{T}_x$ increased in negative magnitude, providing combined translational and rotational loading toward the gastric wall. Meanwhile, $\boldsymbol{F}_a$ and $\boldsymbol{F}_l$ remained comparatively stable, consistent with preserving the deployed interface and retention latch during loading. An orientation sweep using the magnetic dipole model showed that $\boldsymbol{F}_\mathrm{l}$ was largely insensitive to Cap-A pose and $\boldsymbol{F}_\mathrm{a}$ retained its holding direction, whereas the tissue-directed magnitude of $\boldsymbol{F}_\mathrm{p}$ was greatest near $\theta$ = 20°–40° (Fig. S4I). Further decreases in $\theta$ reversed the sign of $\boldsymbol{F}_\mathrm{p}$, predicting a force component directed away from the tissue surface under the modeled misalignment conditions. Subsequent capsule reorientation allowed the $EPM_2$ configuration used for deployment to return the initially deployed interface to its rest state (Fig. 4G). The same source configuration thus supported different operational outcomes depending on capsule pose and initial mechanism state. Cap-A reset while Cap-B remained expanded, with the corresponding calculation preserving an approximately constant $\boldsymbol{F}_l$.

Retention release was examined in a separately recorded sequence using another $EPM_1$ configuration (Fig. 4H). At smaller modeled separations, $\boldsymbol{F}_l$ reversed sign, whereas $\boldsymbol{F}_a$ remained nearly constant and $\boldsymbol{T}_z$ changed comparatively little. The accompanying observations showed latch release and scaffold reconfiguration toward the low-profile linearized state, supporting preferential actuation of the retention latch with limited perturbation of the Cap-A magnetic bias. These staged responses separated interface reset from retention release within the connected assembly: tissue engagement could end while the scaffold remained expanded, and a subsequent magnetic configuration could release the retention constraint (Movie S5).

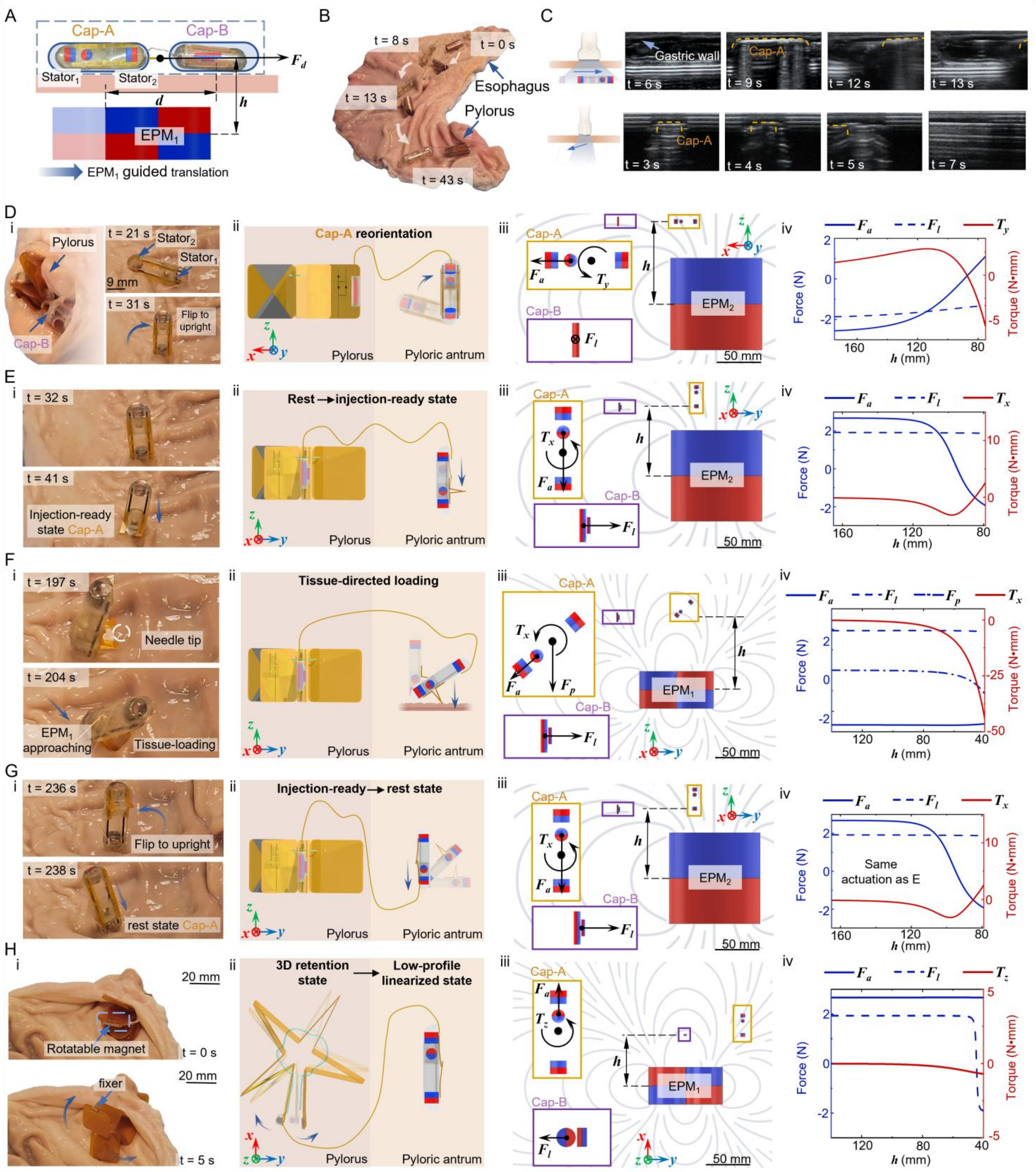

**Fig. 4. Magnetically coordinated navigation, reversible tissue-interface operation, and selective retention release of the tandem capsule robot.**

(**A**) Actuation geometry for tandem translation using external permanent-magnet assembly $EPM_1$. Magnetic coupling to the internal magnets generates a driving-force component, $\boldsymbol{F}_{\mathrm{d}}$, along the indicated translation direction. The horizontal offset $d$ and vertical separation $h$ are defined by the illustrated reference lines.

(**B**) Magnetically guided movement in an opened ex vivo porcine stomach. Images at (t = 0), 8, 13, and 43 s show progression from the esophageal side toward the pyloric region. White arrows indicate the movement path, and blue arrows identify the esophagus and pylorus.

(**C**) B-mode ultrasound visualization of Cap-A translation (upper row; (t = 6), 9, 12, and 13 s) and reorientation (lower row; (t = 3), 4, 5, and 7 s) adjacent to the gastric wall. Corresponding probe–capsule configurations are shown schematically at left. Yellow dashed outlines identify Cap-A, and the blue arrow indicates the gastric wall.

**(D to H)** Coordinated magnetic operations of the connected modules. Cap-A undergoes reorientation, interface deployment, tissue-directed loading, and reset while Cap-B remains deployed, followed by separately triggered retention release. Each row combines ex vivo observations (i), operational schematics (ii), magnetic actuation geometries and force–torque definitions (iii), and calculated force–torque responses as functions of the separation $h$ (iv). $\boldsymbol{F}_a$ denotes the axial magnetic force on the internal mover of Cap-A; $\boldsymbol{F}_l$ denotes the magnetic holding-force component of the Cap-B latch; and $\boldsymbol{F}_p$ denotes the magnetic loading-force component acting on Cap-A. $\boldsymbol{T}_x$, $\boldsymbol{T}_y$, and $\boldsymbol{T}_z$ denote magnetic torque components on Cap-A about the indicated axes. Force and torque signs follow the coordinate conventions shown for each configuration. Scale bars in (iii), 50 mm.

**(D)** Cap-A reorientation using $EPM_2$. Images at (t = 21) and 31 s show reorientation toward an upright configuration while Cap-B remains deployed near the pylorus. With decreasing separation, the calculated $\boldsymbol{T}_y$ becomes negative near the closest sampled positions, consistent with the observed reorientation. $\boldsymbol{F}_a$ also reverses sign, whereas $\boldsymbol{F}_l$ varies comparatively little and retains its sign. The accompanying change in mover bias is compatible with the subsequent deployment stage in (E). Scale bar in (i), 9 mm.

**(E)** Transition from the rest state to the injection-ready state using $EPM_2$. Images at (t = 32) and 41 s show deployment of the kirigami interface. The calculated $\boldsymbol{F}_a$ reverses sign, providing an axial drive for mover translation, while $\boldsymbol{F}_l$ remains approximately constant. The $\boldsymbol{T}_x$ excursion is small relative to the loading torque in (F). These responses support internal-interface switching while preserving the retention-latch bias.

**(F)** Tissue-directed loading using $EPM_1$. Images at (t = 197) and 204 s show the exposed needle tip and subsequent capsule loading toward the gastric wall as $EPM_1$ approaches. In the modeled configuration, $\boldsymbol{F}_p$ shifts into the downward attractive direction and $\boldsymbol{T}_x$ becomes increasingly negative, providing combined translational and rotational loading toward the tissue. $\boldsymbol{F}_a$ and $\boldsymbol{F}_l$ remain comparatively stable, consistent with maintaining the deployed interface and locked retention scaffold during loading.

(**G**) Return from the injection-ready state to the rest state using $EPM_2$. Following capsule reorientation, images at (t = 236) and 238 s show interface reset. The same $EPM_2$ actuation configuration as in (E) is applied after reorientation, with the interface initially deployed. The calculated $\boldsymbol{F}_a$ reverses sign while $\boldsymbol{F}_l$ remains approximately constant, supporting mover-driven reset without release of the retention scaffold.

(**H**) Cap-B latch release and scaffold reconfiguration using $EPM_1$. Images at (t = 0) and 5 s show magnetic-latch actuation and reconfiguration from the expanded retention state toward a low-profile linearized state. As the modeled separation decreases, $\boldsymbol{F}_l$ reverses sign, whereas $\boldsymbol{F}_a$ remains nearly constant and $\boldsymbol{T}_z$ changes comparatively little. These responses support preferential latch actuation with limited perturbation of the Cap-A mover bias. Scale bars in (i), 20 mm. Time labels refer to the respective recorded sequences; (H) shows a separate release sequence. Magnetic operation is further illustrated in Movie S5.

## Enclosed gastric operation and localized subsurface tracer deposition

Operation within an enclosed stomach required the connected assembly to navigate the lumen, deploy the retention scaffold and preserve Cap-A mobility for subsequent tissue engagement. We evaluated this sequence in an enclosed ex vivo porcine stomach under endoscopic visualization (Fig. 5A–C). The modules were introduced through the esophageal opening, and the lumen was distended through a pressure inlet. External magnetic guidance moved the assembly toward the pyloric/antral region while the flexible tether maintained intermodule connection during repositioning (Fig. 5A). Both modules were visible at the selected deployment location at 40 s. Progressive shell dissolution exposed the Cap-B scaffold at 63 s, with further expansion visible at 108 s in the navigation/deployment sequence (Fig. 5B).

Following scaffold deployment, $EPM_2$ repositioning and reorientation brought Cap-A from its protected rest configuration to the injection-ready state. $EPM_1$ then directed the exposed interface toward the gastric wall for tissue loading, followed by disengagement and structural reset (Fig. 5C). In the separately recorded Cap-A actuation sequence, the interface was visibly deployed at 54 s, tissue-directed loading occurred at 331 s, and the low-profile rest state was restored at 397 s. Cap-A remained tethered to the deployed Cap-B scaffold throughout the illustrated operation. The sequence demonstrated that interface exposure, loaded tissue contact and reset could be completed within the enclosed gastric lumen while preserving the expanded retention structure (Movie S6).

In a separate iron-dextran delivery assay, we examined the anatomical location of material deposited through the Cap-A interface. Prussian blue staining with nuclear fast red counterstaining identified localized tracer-associated blue staining beneath the luminal surface within the mucosal–submucosal compartment, spatially separated from the muscularis propria in the examined sections (Fig. 5D). Higher-magnification imaging resolved deposits in the submucosa adjacent to the glandular mucosa (Fig. 5E). Color-space segmentation further delineated tracer-associated regions and described their spatial extent in the representative fields (Supplementary Note 3 and Fig. S9). The endoscopic sequence and tracer histology therefore supported complementary endpoints: coordinated reversible operation within the enclosed lumen and anatomical localization of subsurface payload deposition.

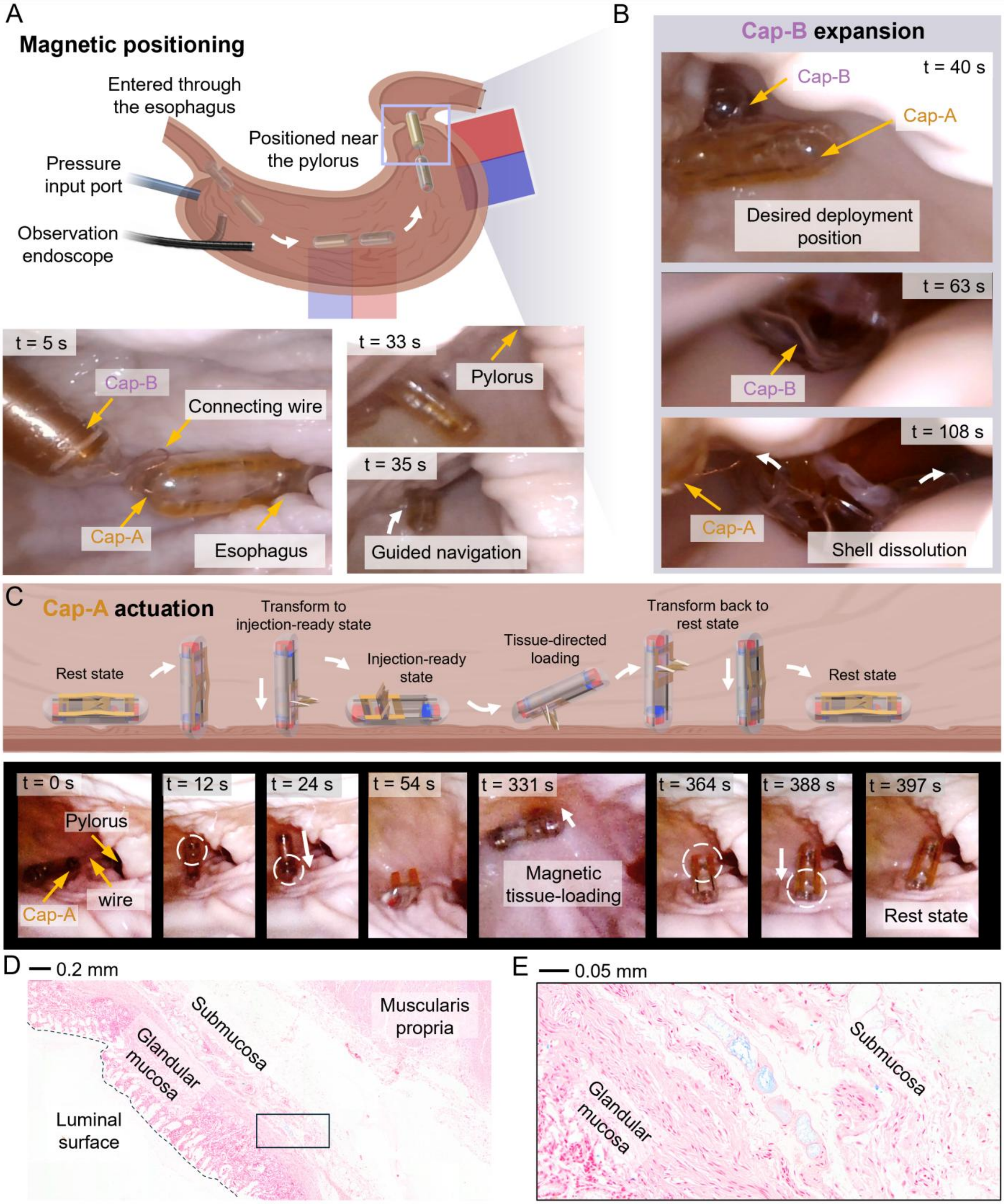

**Fig. 5. Coordinated magnetic operation in an enclosed ex vivo stomach and histological verification of submucosal tracer localization.**

(**A**) Magnetically guided positioning within an enclosed ex vivo porcine stomach. The connected Cap-A and Cap-B modules were introduced through the esophageal opening, and the gastric lumen was distended through a pressure inlet for endoscopic visualization. The schematic illustrates magnetic navigation toward the pyloric region. Representative endoscopic images show both modules and the intermodule tether shortly after introduction (t = 5 s), followed by magnetic guidance toward the pylorus (t = 33 and 35 s).

(**B**) Cap-B expansion within the gastric lumen. Both modules are visible at the selected deployment location at (t = 40) s. Subsequent frames at (t = 63) and 108 s document progressive shell dissolution, scaffold exposure, and expansion. White arrows in the final frame highlight the shell-dissolution region.

(**C**) Reversible Cap-A operation following Cap-B deployment, with the modules remaining connected through the tether. The upper schematic summarizes capsule reorientation, kirigami deployment from the rest state to the injection-ready state, tissue-directed loading, and interface retraction. Representative endoscopic frames show initial positioning near the pylorus (t = 0 s), capsule reorientation and interface deployment (t = 12 and 24 s), the injection-ready configuration (t = 54 s), tissue-directed magnetic loading (t = 331 s), disengagement and structural reset (t = 364 and 388 s), and return to the low-profile rest state (t = 397 s). White dashed circles highlight the local operating region, and white arrows indicate capsule motion or magnetic loading. Time labels in (A) and (B) refer to the navigation/deployment sequence, whereas those in (C) refer to the Cap-A actuation sequence. Endoscopically observed operation is further illustrated in Movie S6.

(**D**) Representative low-magnification gastric section following Cap-A–mediated iron-dextran delivery, stained with Prussian blue and counterstained with nuclear fast red. Localized blue staining is present within the mucosal–submucosal compartment, spatially separated from the muscularis propria in the displayed section. The glandular mucosa, submucosa, and muscularis propria are labeled. The dashed line traces the visible luminal surface, and the box identifies the region shown at higher magnification in (E). Scale bar, 0.2 mm.

(**E**) Higher-magnification view of the boxed region in (D), resolving localized Prussian blue–positive tracer-associated staining in the submucosa adjacent to the glandular mucosa. Scale bar, 0.05 mm. Color-based segmentation methods and corresponding tracer-associated region masks are provided in Supplementary Note 3 and Fig. S9.

## Endoscopic deployment, seven-day gastric residence, and acute gastric tissue assessment

We evaluated gastric residence over seven days in a 44-kg pig and examined gastric tissue after 8 h of device residence in a second pig (Fig. 6). In the longitudinal study, endoscopic retrieval forceps introduced the connected assembly under general anesthesia (Fig. 6A and Fig. S10). Saline facilitated shell dissolution and Cap-B expansion near the pyloric antrum following release from the forceps (Fig. 6D). Adjusting the position and orientation of $EPM_2$ produced observable device reorientation and repositioning within the stomach, establishing magnetic maneuverability during deployment (Fig. 6B,C and Movie S7).

The animal received standard pelleted swine feed during follow-up. Day-0 radiography identified the magnetic components after placement, and CT on days 3, 5 and 7 localized these components within the stomach at every scheduled examination (Fig. 6E,F). Because the F-PCB scaffold was largely radiolucent, CT primarily tracked the radiopaque capsule components. Qualitative comparison showed limited positional variation between days 3 and 5, followed by a larger intragastric shift by day 7. Day-7 endoscopy directly confirmed that Cap-B remained expanded and connected to Cap-A within the gastric lumen; inspection of the recovered assembly showed preservation of the visible intermodule connection (Fig. 6G). These complementary observations documented seven-day gastric residence in the evaluated animal, with direct confirmation of the expanded scaffold at the endpoint.

On the day after Cap-B latch unlocking, radiography and endoscopy localized the same device in the rectum of the pig used for the seven-day residence study (Fig. 6H). These observations support gastrointestinal transit after retention release; complete spontaneous excretion was not evaluated because the device was retrieved from the rectum. An assembled-device extract assay provided a separate assessment of cellular responses. Following seven-day extraction in PBS at 25 °C, medium containing 50% (v/v) device extract or the corresponding PBS vehicle control was applied to L929 fibroblasts for 72 h. Representative live/dead images showed predominantly calcein-positive cells in both groups (Fig. 6I and Fig. S11).

In the second pig, we examined gastric tissue from the device-contact site after 8 h of residence (Fig. 6J, top, and Fig. S12). To assess compression by the capsule body independently of needle-mediated tissue entry, we kept the kirigami interface retracted and applied an external load of approximately 5 N through Cap-A against the gastric wall after laparotomy. This load was about 15 times the magnetic loading force of 0.34 N measured for Cap-A at a source–device separation of 47 mm (Fig. S4) and was comparable to the 5-N preload previously used to attach capsule-sized devices to the gastric mucosa in pigs (*28*). Histological sections from the loaded site showed localized submucosal separation. The muscularis propria remained continuous, and no full-thickness defect was visible in the examined sections (Fig. 6J, bottom).

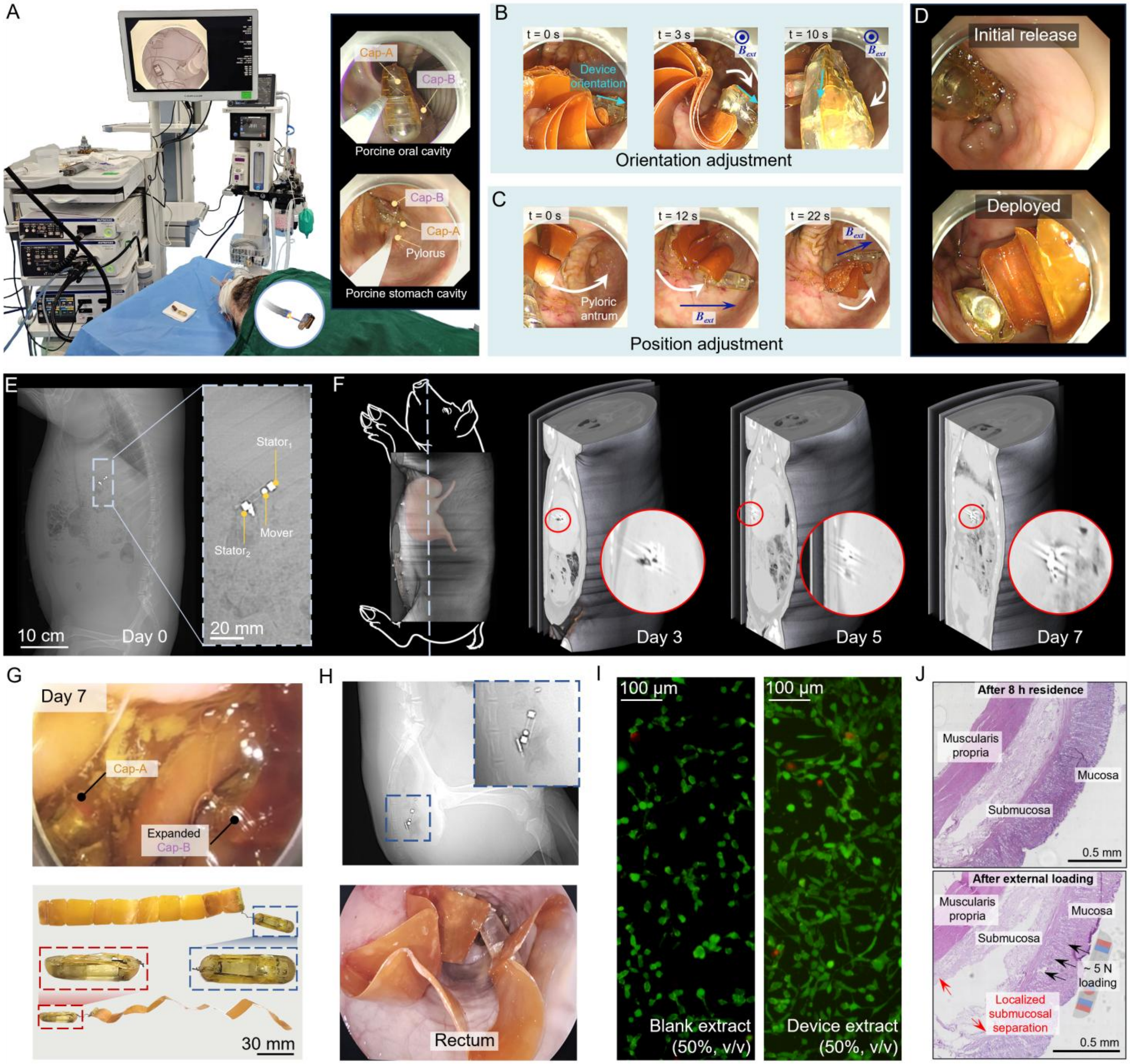

**Fig. 6. In vivo deployment, magnetic manipulation, and seven-day gastric residence of the tandem capsule robot.** The seven-day residence study and the 8-h tissue assessment were conducted in different pigs, with one animal evaluated for each endpoint. Rectal imaging and extract-based cell assays provide complementary observations.

(**A**) Endoscopic, forceps-assisted delivery under general anesthesia. The experimental setup and endoscopic views show the connected Cap-A and Cap-B modules during upper gastrointestinal introduction, with representative views in the oral cavity and stomach near the pylorus.

(**B**) Endoscopically observed magnetic orientation adjustment using $EPM_2$. Frames at t = 0, 3, and 10 s show reorientation of the device during gastric deployment. Curved white arrows indicate rotational motion.

(**C**) Endoscopically observed magnetic position adjustment near the pyloric antrum using $EPM_2$. Frames at t = 0, 12, and 22 s show device repositioning within the stomach. Blue $\boldsymbol{B}_{\text{ext}}$ symbols in (B) and (C) indicate the applied magnetic-field directions, and white arrows indicate device movement. Time labels refer to the respective recorded sequences.

(**D**) Endoscopic views immediately after release from the delivery forceps, with capsule packaging still visible (top), and after expansion of the Cap-B scaffold near the pyloric antrum (bottom). Delivery and manipulation procedures are further illustrated in Fig. S10 and Movie S7.

(**E**) Day-0 radiographic localization following gastric placement. The enlarged region identifies radiopaque magnetic components, including the stators and mover. Scale bars, 10 cm in the overview and 20 mm in the inset.

(**F**) Longitudinal computed tomography (CT) assessment. Volume renderings acquired on days 3, 5, and 7 localize the radiopaque device components within the stomach at each scheduled imaging time point. The schematic indicates the approximate gastric region, and red circles identify the device signatures and corresponding enlarged views. Together with the day-7 endoscopy in (G), these observations support gastric residence over the seven-day observation period.

(**G**) Day-7 gastric endoscopy and examination after subsequent rectal retrieval. The endoscopic view shows Cap-A and the expanded Cap-B scaffold within the stomach on day 7. Photographs below show the assembly retrieved from the rectum on the day after latch unlocking, with the intermodule connection visibly intact. Scale bar, 30 mm.

(**H**) Rectal localization and retrieval after retention release. The radiographic overview and enlarged region show the radiopaque magnetic components in the pelvic region, while the endoscopic view documents the device configuration within the rectal lumen.

(**I**) Assembled-device extract assessment of cell viability. Representative live/dead fluorescence images show L929 fibroblasts after 72 h of exposure to medium containing 50% (v/v) blank extract (PBS vehicle control; left) or device extract (right). Device extracts were prepared by incubating the assembled device in phosphate-buffered saline (PBS) at 25 °C for seven days (Fig. S11). Calcein and propidium iodide identify viable cells in green and membrane-compromised cells in red, respectively. Predominantly viable cells are visible in both fields. Scale bars, 100 μm.

(**J**) Acute device-contact tissue assessment in a second pig. Representative hematoxylin and eosin–stained sections show gastric tissue after 8 h of residence (top) and following additional external loading (bottom). After laparotomy, an approximately 5-N external load was applied through Cap-A against the gastric wall while the kirigami mechanism remained in its retracted rest state. The mucosal, submucosal, and muscularis layers are labeled. Black arrows mark the local mucosal surface, and red arrows identify localized submucosal separation in the loaded specimen. No full-thickness discontinuity is visible in the displayed sections. Device localization and tissue sampling are illustrated in Fig. S12. Scale bars, 0.5 mm.

## Functional extensions of the tandem capsule robot for sensing and localized outputs

We evaluated separate sensing and output configurations to extend the functional roles of the retention scaffold, conductive tether and deployable tissue interface (Fig. 7). For temperature readout, a chipless RF prototype combined a thermistor-loaded bowtie antenna with amplified external interrogation and an auxiliary H-field pickup (Fig. 7A) (*29*). Measurements over 25–60 °C recorded temperature-dependent changes in the reflection channel, S11, and the coupled-response channel, S21, alongside a wired relative-resistance reference. Under the displayed conditions, S21 exhibited a larger temperature-dependent excursion than S11. Comparative measurements in air, Ecoflex, chicken tissue and porcine stomach tissue examined the effects of amplification, intervening medium and antenna separation (Supplementary Note 4 and Figs. S13 and S14). With porcine stomach tissue interposed at a 4.2-cm antenna separation, the amplified S21 channel retained a larger response variation than reflection readout, supporting this approach for subsequent integration with Cap-B.

The sensing layout also provided a basis for a conceptual extension toward chemical and digestion monitoring (Fig. 7B). The schematic pairs a spiral sensing antenna with the PEDOT:PSS/gluten film reported in our previous work (*30*). Protein digestion changes the resistance of this composite, providing a candidate sensing element for future RF interrogation within the scaffold-based layout. With the thermistor positioned near a bleeding gastric ulcer (*31*), RF readout could track local temperature during thermal hemostasis. A future pH-sensitive element could monitor intragastric pH during acid-suppressive treatment for gastric ulcers.

Ingestible interfaces have demonstrated battery-free gut electrostimulation (*21*) and gastric electrical stimulation for hunger-regulating hormone modulation (*17*). Beyond sensing, we implemented wireless energy reception on Cap-B and electrode output on Cap-A through the conductive tether (Fig. 7C and Fig. S15). The RF excitation setup was adapted from our previous work (*32, 33*). Cap-B incorporated a two-layer, 34-turn receiving coil with an outer diameter of 17 mm, connected to paired electrodes on the needle-bearing panel of Cap-A. Tissue loading reduced the peak electrode voltage relative to the open-circuit condition. At the sampled transmitter–receiver separations, the tissue-loaded output exceeded the illustrative 5-V reference at 55 mm and fell below it at 60 mm. This configuration demonstrated battery-free electrical output through a division of functions between scaffold-based energy reception and tissue-facing electrode contact. A prospective application is localized gastric electrical stimulation for refractory nausea and vomiting in gastroparesis (*34, 35*), subject to validation of electrode placement, stimulation parameters and physiological responses.

The deployable needle-bearing assembly also accommodated localized thermal output. A resistive wire coupled to the 30-gauge needle produced localized heating when powered at 0.95 W for 5 s, as shown by thermal imaging (Fig. 7D). A potential application is focal thermal hemostasis for bleeding gastric ulcers (*36*). Evaluating the needle for this purpose would require measuring thermal spread and vessel sealing under controlled tissue contact (*37*).

For externally triggered fluidic output, Cap-A Configuration II incorporated a payload reservoir connected to the 30-gauge needle (Fig. 7E). The reservoir contained RF-responsive heating particles, a model payload and a perfluorohexane/perfluoropentane working fluid mixed at 55:45 (v/v). Perfluorohexane has previously been evaluated clinically for intratracheal administration in patients with smoke inhalation injury (*38*), while perfluoropentane, formulated as a perflenapent emulsion, has undergone clinical safety assessment as an ultrasound contrast agent (*39*). RF excitation heated the particles and promoted working-fluid vaporization, generating pressure that expelled the payload through the needle. Reservoir-level images documented the RF-off and RF-on states, while capsule-level and gross tissue photographs documented release at an ex vivo gastric tissue site. A potential application of RF-triggered release is the local delivery of epidermal growth factor to gastric ulcer margins. In a rat model, submucosal injection of this growth factor around the ulcer accelerated healing (*40*).

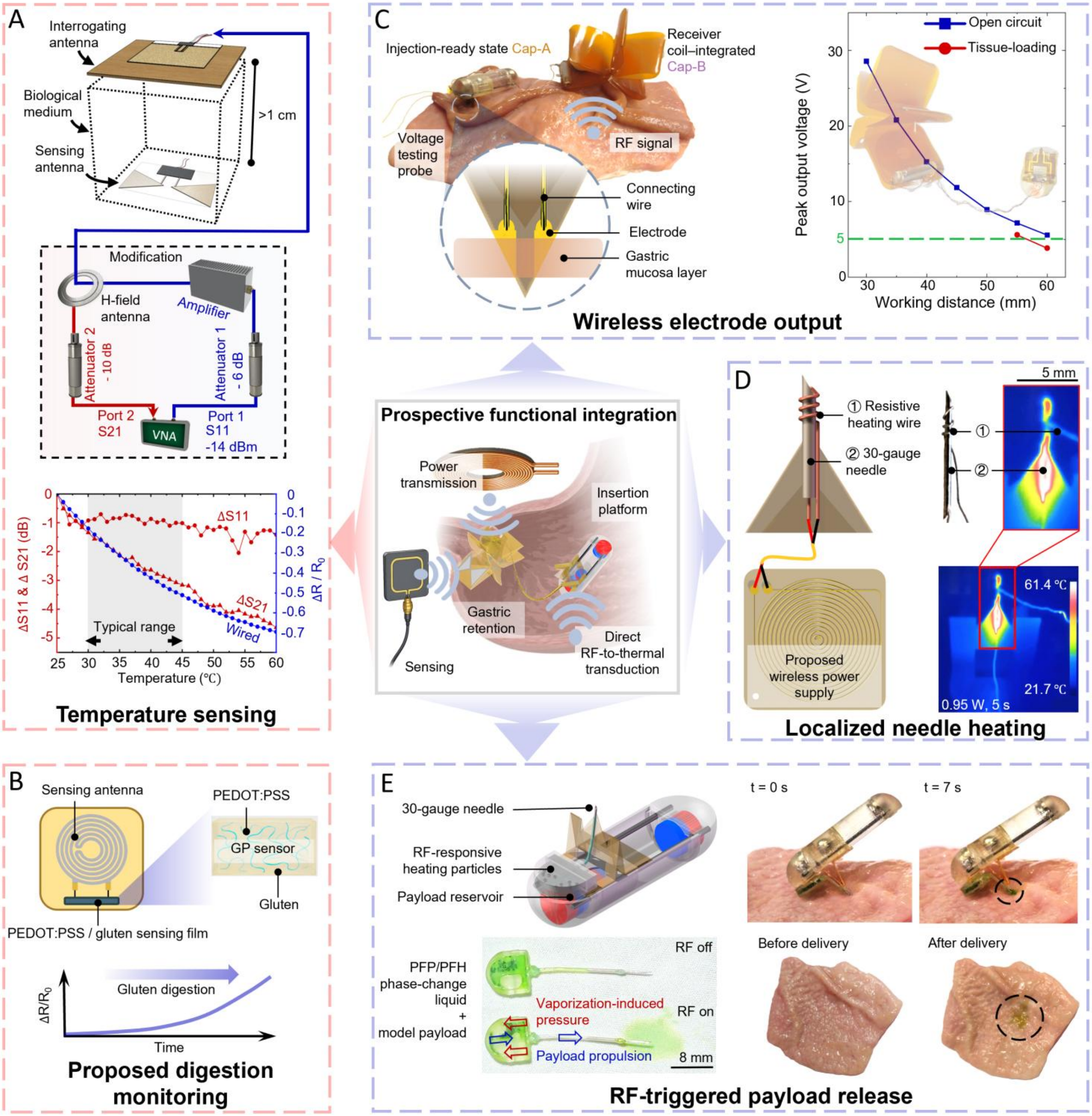

**Fig. 7. Functional configurations for wireless sensing and localized electrical, thermal, and fluidic output.** The central schematic outlines prospective integration of sensing, power reception, and local outputs within the tandem capsule architecture. Panels A, C, D, and E show separately evaluated configurations, whereas B presents a conceptual chemical-sensing extension.

**(A)** Chipless radio-frequency (RF) temperature readout. An external interrogating antenna couples to a thermistor-loaded sensing antenna across a biological medium; the schematic indicates an antenna separation greater than 1 cm. The readout circuit comprises a vector network analyzer (VNA), an RF amplifier, 6- and 10-dB attenuators, and an auxiliary H-field pickup. The indicated VNA port-1 setting is −14 dBm, and the auxiliary pickup provides an S21-based coupled-response channel through port 2. Temperature-dependent ΔS11 (red circles) and ΔS21 (red triangles) are plotted alongside the wired relative-resistance change, $\Delta R/R_0$ (blue circles), over 25–60 °C. The S21 channel exhibits a larger temperature-dependent excursion than the S11 channel under the displayed conditions. Readout configuration and measurements across different media are provided in Supplementary Note 4 and Figs. S13 and S14.

**(B)** Proposed RF readout of protein digestion. The schematic pairs a spiral antenna with a PEDOT:PSS/gluten sensing film. Digestion of the gluten component increases film resistance (*30*), providing a potential signal for RF readout from Cap-B.

**(C)** Wireless power reception and intermodule electrode output. A two-layer, 34-turn receiving coil with an outer diameter of 17 mm is incorporated into Cap-B and supplies paired Cap-A electrodes through the intermodule tether (Fig. S15). The ex vivo configuration and enlarged schematic show the electrode–tissue interface. Peak electrode voltage is plotted against transmitter–receiver separation. Blue squares show open-circuit measurements, and red circles show tissue-loaded measurements at 55 and 60 mm. The tissue-loaded output exceeds the illustrative 5-V reference at 55 mm and falls below it at 60 mm. The green dashed line marks this reference.

**(D)** Localized needle heating. A resistive wire coupled to a 30-gauge needle served as the heating element on Cap-A. The thermal image shows localized heating of the needle assembly with an electrical input of 0.95 W applied for 5 s. The receiving coil illustrates a proposed wireless power supply.

**(E)** RF-triggered model-payload release. A reservoir connected to a 30-gauge needle contains RF-responsive heating particles, a model payload, and a perfluorohexane/perfluoropentane (PFH/PFP) phase-change working fluid. RF heating induces vaporization of the working fluid, generating reservoir pressure that drives payload ejection through the needle. Reservoir-level images show the RF-off and RF-on states. Capsule-level photographs at ($t = 0$) and 7 s show release at an ex vivo gastric tissue site, and gross tissue photographs show the corresponding appearance before and after delivery. Dashed circles highlight the release sites. Scale bar, 8 mm in the reservoir images.

# Discussion

Here, we establish a battery-free tandem architecture that allows tissue engagement to end while the gastric-retention scaffold remains expanded. Cap-A provides a protected interface that can be exposed, loaded toward tissue and returned to its low-profile state, while Cap-B maintains the expanded geometry required for retention. These operations were coordinated in an enclosed ex vivo stomach, with subsequent scaffold release demonstrated in a separate magnetic sequence (Figs. 4D–H and 5C). The architecture therefore separates the duration of gastric residence from the duration of penetrating contact, providing a mechanical foundation for making tissue access available during residence without requiring continuous embedding of the tissue-facing element.

Figure 8 situates the tandem capsule along two design requirements that have largely been addressed separately: gastric residence and tissue interaction. Gastric-resident electronics and responsive delivery systems extend the window for wireless operation or luminal drug release but do not provide reversible access beneath the mucosa (*5, 6*). Tissue-interfacing devices instead achieve wall delivery or attachment using dissolvable milliposts, microneedles, penetrating theragrippers, or retained biodegradable barbs (*19, 41-43*); in these systems, engagement is generally single-use or remains coupled to payload deposition or tissue attachment. Retractable liquid-injecting gastric capsules and inductively triggered capsule robots have demonstrated needle withdrawal after delivery (*18, 44*), but not withdrawal while a separate gastric-retention structure remains deployed. The qualitative classification in Fig. S16 places the present architecture in both the mucosal-contact and needle-mediated submucosal-access categories. Interface deployment, tissue loading, retraction, and reset were demonstrated with the retention scaffold expanded, whereas submucosal localization was verified in a separate ex vivo experiment. The relevant distinction is therefore not tissue entry or needle withdrawal alone, but their decoupling from retention: the tissue interface can return to its protected state while the connected scaffold remains expanded, and the retention constraint can be released later through an independent operation.

Building on the MagCeptor design principle established in our previous work, the tandem architecture uses local magnetic interactions, capsule pose and actuation order to deploy and reset Cap-A while keeping Cap-B latched. A separate magnetic command subsequently releases the scaffold (Fig. 4). The mechanical tests identify scaffold configuration and tip geometry as distinct design variables for resisting pyloric extraction and enabling tissue entry, respectively (Figs. 2F–I and 3F; Fig. S8B). Tracer histology further confirmed localized deposition within the mucosal and submucosal tissue in the examined sections (Fig. 5D,E).

Separate demonstrations of RF sensing, electrode output, needle heating and triggered release illustrate how the architecture can accommodate different functions (Fig. 7). The electrode configuration demonstrates a specific advantage of the tandem design: Cap-B receives energy, the tether transmits it and Cap-A provides local electrical output at the tissue interface. Further development will require characterization of the local RF field and off-target tissue heating under the intended operating conditions.

Seven-day gastric residence was demonstrated in one pig, with endoscopic confirmation of the expanded scaffold at day 7. The observed intragastric displacement highlights the need to reacquire the target before repeat intervention (Fig. 6F,G). In a separate 8-h assessment in a second pig, histology following additional loading through retracted Cap-A showed localized submucosal separation, with no full-thickness discontinuity visible in the examined sections (Fig. 6J). Contact geometry and loading history are therefore important considerations when evaluating tissue tolerance during repeat operation. Gastric residence and acute tissue contact were assessed separately, with one animal per endpoint. An adequately powered, controlled large-animal study should test whether the device can re-engage the same gastric target on different days and assess both cumulative tissue injury and a prespecified therapeutic outcome for the intended indication.

Operation at greater source-to-device distances presents a further engineering challenge because magnetic switching and tissue loading require different combinations of field direction, field magnitude and gradient. At a source-to-device distance of 100 mm, simulations predict that increasing the diameter and length of each $EPM_1$ cylinder from 40 to approximately 110 mm would generate a magnetic loading force comparable to the 0.25 N measured at needle entry with Configuration II in ex vivo porcine gastric tissue (Fig. S4G). The analytical actuator model and force–torque calculations provide a basis for examining these requirements jointly. Extending the analysis across source distance, orientation error, capsule pose and mechanism parameters could identify operating ranges that preserve the required states throughout each maneuver. Such analysis could guide reductions in kirigami resistance and guide friction, adjustment of mover–stator interactions, and selection of tissue-interface geometry while accounting for unintended switching or latch release. Image-guided magnetic positioning would additionally support target reacquisition and alignment before loading.

Endoscopic placement is the established delivery route for the current assembly; oral administration of the connected capsule packages remains to be assessed. Magnetic linearization and distal colorectal imaging document complementary reconfiguration and transit observations, but do not yet establish a continuous sequence from gastric release to complete excretion. Further development should connect delivery, residence, intervention and clearance within an application-specific operating protocol. A defined gastric disease indication would then guide interface geometry, intervention frequency, payload requirements and local exposure limits, linking the demonstrated mechanical coordination to a focused therapeutic objective.

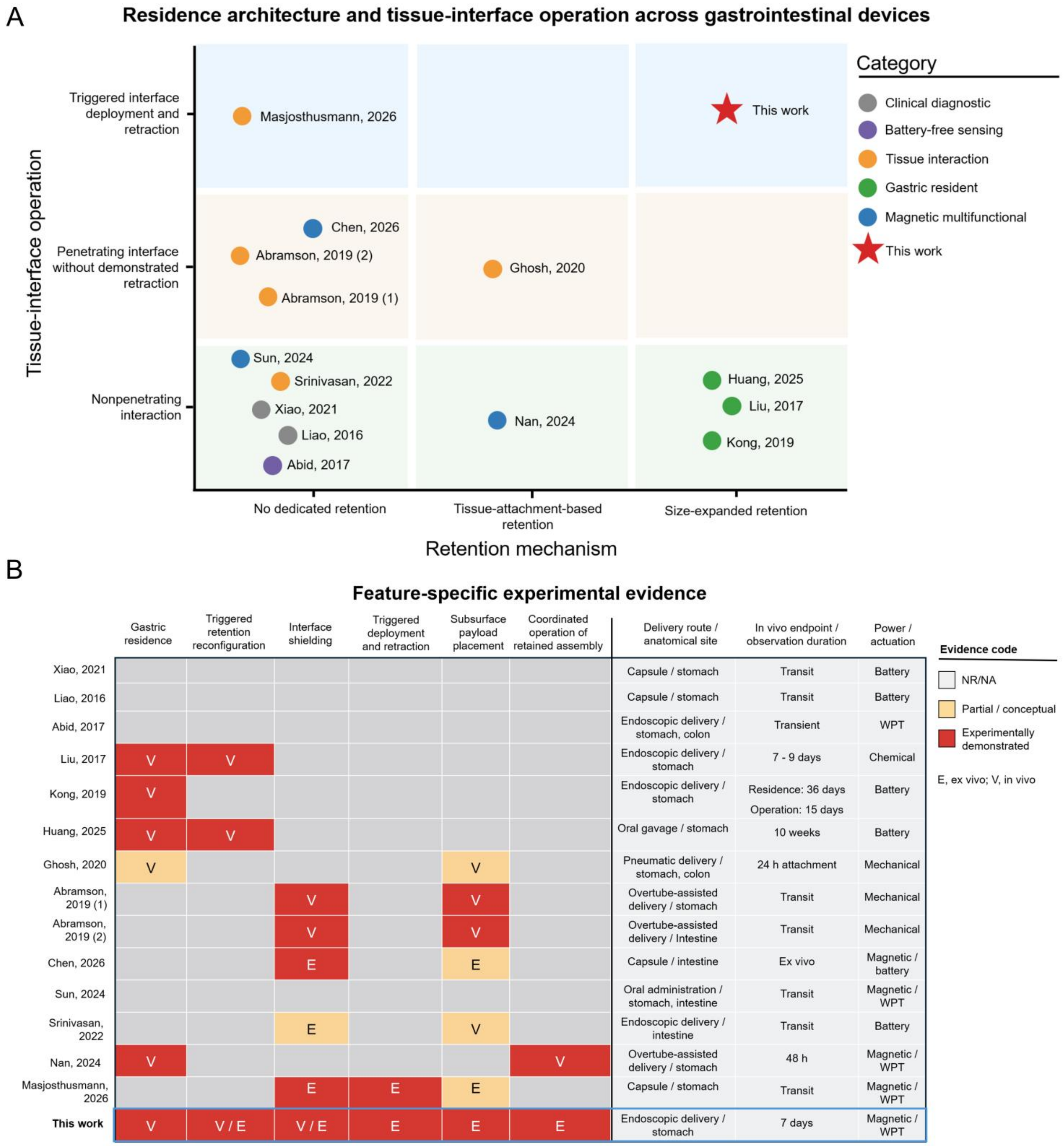

B

**Feature-specific experimental evidence**

| | Gastric residence | Triggered retention reconfiguration | Interface shielding | Triggered deployment and retraction | Subsurface payload placement | Coordinated operation of retained assembly | Delivery route / anatomical site | In vivo endpoint / observation duration | Power / actuation |
|---|---|---|---|---|---|---|---|---|---|
| Xiao, 2021 | | | | | | | Capsule / stomach | Transit | Battery |
| Liao, 2016 | | | | | | | Capsule / stomach | Transit | Battery |
| Abid, 2017 | | | | | | | Endoscopic delivery / stomach, colon | Transient | WPT |
| Liu, 2017 | V | V | | | | | Endoscopic delivery / stomach | 7 - 9 days | Chemical |
| Kong, 2019 | V | | | | | | Endoscopic delivery / stomach | Residence: 36 days<br>Operation: 15 days | Battery |
| Huang, 2025 | V | V | | | | | Oral gavage / stomach | 10 weeks | Battery |
| Ghosh, 2020 | V | | | | V | | Pneumatic delivery / stomach, colon | 24 h attachment | Mechanical |
| Abramson, 2019 (1) | | | V | | V | | Overtube-assisted delivery / stomach | Transit | Mechanical |
| Abramson, 2019 (2) | | | V | | V | | Overtube-assisted delivery / Intestine | Transit | Mechanical |
| Chen, 2026 | | | E | | E | | Capsule / intestine | Ex vivo | Magnetic / battery |
| Sun, 2024 | | | | | | | Oral administration / stomach, intestine | Transit | Magnetic / WPT |
| Srinivasan, 2022 | | | E | | V | | Endoscopic delivery / intestine | Transit | Battery |
| Nan, 2024 | V | | | | | V | Overtube-assisted delivery / stomach | 48 h | Magnetic / WPT |
| Masjosthusmann, 2026 | | | E | E | E | | Capsule / stomach | Transit | Magnetic / WPT |
| **This work** | V | V / E | V / E | E | E | E | Endoscopic delivery / stomach | 7 days | Magnetic / WPT |

**Evidence code**

NR/NA

Partial / conceptual

Experimentally demonstrated

E, ex vivo; V, in vivo

**Fig. 8. Comparison of residence architectures and tissue-interface operation across gastrointestinal devices** (*5, 6, 19-21, 41, 42, 44-50*)**.**

(**A**) Categorical map of representative platforms organized by retention mechanism and tissue-interface operation. Retention categories distinguish devices without dedicated retention, tissue-attachment-based systems, and size-expanded retention structures. Interface categories distinguish nonpenetrating interaction, penetrating interfaces without demonstrated retraction, and triggered interface deployment and retraction. Colors identify the platform categories listed in the legend, and author–year labels identify the corresponding studies. The red star highlights the tandem capsule robot, which combines a size-expanded retention scaffold with a tissue interface that can be deployed on demand and returned to a protected rest state. Positions indicate architectural classes rather than quantitative performance rankings.

(**B**) Feature-specific evidence for gastric residence, triggered retention reconfiguration, interface shielding, triggered interface deployment and retraction, subsurface payload placement, and coordinated operation of the retained assembly. Red cells indicate experimental demonstration, yellow cells indicate partial demonstration or conceptual configurations, and gray cells indicate features not reported or not applicable (NR/NA). E and V denote ex vivo and in vivo evidence, respectively; combined codes indicate evidence in both settings. Adjacent columns summarize delivery route and anatomical site, the reported in vivo endpoint and observation duration, and the power source or actuation method. WPT denotes wireless power transfer. For the present robot, in vivo observations comprise endoscopic delivery, magnetic positioning, scaffold expansion, and seven-day gastric residence. Reversible Cap-A interface operation, subsurface tracer placement, and magnetic latch release with scaffold linearization were evaluated ex vivo. Separate sensing and local-output configurations are presented in Fig. 7. Entries summarize the configurations and conditions evaluated in each study and do not imply simultaneous in vivo validation of all listed functions.

## Acknowledgments

**Funding:** This work was supported by the Hong Kong Research Grants Council (RGC) through the Collaborative Research Fund (CRF C4026-21GF), the General Research Fund (GRF 14203323), and the Research Impact Fund (RIF R4020-22); in part by the NSFC/RGC Joint Research Scheme 2022/23 (N_CUHK420/22); and by the Guangdong Basic and Applied Basic Research Foundation (Grant No. 2021B1515120035).

**Author contributions:** Conceptualization: Baijia L., SY, GP, and HR. Methodology: Baijia L., SY, and GP. Investigation: Baijia L., SY, GP, ZL, YY, SS, RZ, TZ, JF, Botao L., JX, and XL. Visualization: Baijia L., SY, GP, YY, TZ, and WY. Supervision: SY, HR. Writing—original draft: SY, Baijia L., and GP. Writing—review & editing: SY, HR.

**Competing interests:** Authors declare that they have no competing interests.

**Data and materials availability:** All data needed to evaluate the conclusions in the paper are present in the paper and/or the Supplementary Materials.